\documentclass[prd,aps,preprint,superscriptaddress]{revtex4-1}%
\usepackage{amsmath}
\usepackage{graphicx}
\usepackage{bm}
\usepackage{subcaption} 
\usepackage[colorlinks,allcolors=blue]{hyperref}

\usepackage{hepnames}    
\usepackage{physics}     
\usepackage{color}
\usepackage{orcidlink}

\newcommand{\bea} {\begin{eqnarray}}
\newcommand{\eea} {\end{eqnarray}}

\newcommand{\beq} {\begin{equation}}
\newcommand{\eeq} {\end{equation}}

\newcommand{\missE}{E_T^{\mathrm{miss}}}

\def\beq{\begin{equation}}
\def\eeq{\end{equation}}

\def\to {\rightarrow}

\begin{document}

\title{Probing a Long-Lived Extended Higgs via Its Lepton-Flavor-Violating Decay into $\mu\tau$  at the LHC}


\author{Shuo Yang}
\email{shuoyang@lnnu.edu.cn(corresponding author)}
\affiliation{School of Physics and Electronic Technology, Liaoning Normal University, Dalian, 116029, China}

\author{Li-Yuan Du}
\email{15141806254@163.com}
\affiliation{School of Physics and Electronic Technology, Liaoning Normal University, Dalian, 116029, China}

\author{Lei Wang}
\email{leiwang@ytu.edu.cn(corresponding author)}
\affiliation{Physics department, Yantai University, Yantai, 116029, China} 



\begin{abstract}
Current collider searches for lepton flavor violation (LFV) decays of the Standard Model Higgs boson and additional scalars have mainly focused on prompt decay modes, leaving significant opportunities to explore long-lived scalars with LFV decays. 
In this work, we study the LFV decay of a long-lived extended Higgs particle into $\mu  \tau$, focusing on the displaced-vertex (DV) signatures. To the best of our knowledge, this is the first dedicated study of this kind. To illustrate the phenomenology, we adopt the two-Higgs-doublet model with $Z_4$ symmetry (Z4-2HDM) as a showcase scenario, in which the pseudoscalar $A$ couples to $\mu \tau$ as allowed by the $Z_4$ symmetry and becomes long lived when this coupling is sufficiently suppressed. We investigate two signal channels: $l^{+}l^{-}$ +DVs and $l^{\pm}+\missE $+ DVs, 
and present the detection sensitivity reach for $m_A$ in the mass range $10~\text{GeV}\lesssim m_A \lesssim 100~\text{GeV}$ in the Z4-2HDM.  

\end{abstract}
\maketitle
\flushbottom

\section{Introduction}
\label{sec:intro}

The discovery of the Higgs boson in 2012 at the LHC~\cite{ATLAS:2012yve,CMS:2012qbp} presented us with a fundamental spin‑zero state, naturally raising the question: are there other elementary scalar particles? 
Additional scalar particles with flavor-changing couplings provide a well-motivated avenue for exploring physics beyond the Standard Model (SM). Such interactions can arise in a variety of extensions of the scalar and fermion sectors. They can lead to distinctive flavor-changing signatures at both low- and high-energy experiments, offering complementary probes of the flavor structure of new physics. Collider searches for additional scalars have therefore extensively explored flavor-changing decays into fermions of different flavors, with most existing analyses focusing on scenarios in which the new scalar decays promptly at the interaction point. Despite these extensive efforts, no evidence for additional scalar particles with flavor-changing interactions has been found to date.

In recent years, increasing attention has been  shifted towards the possibility of new physics manifesting itself as long-lived particles (LLPs), which have so far escaped the traditional prompt searches at the LHC (For recent reviews on LLPs studies, we refer to Refs~\cite{Alimena:2019zri,Lee:2018pag,Beacham:2019nyx,Jeanty:2025wai,Alimena:2025kjv}). This interest is motivated not only by the absence of evidence for new particles in conventional searches at the LHC, but also by the fact that LLPs arise naturally in a wide range of new physics models. 

An LLP with a sufficiently small decay width, arising from suppressed couplings, restricted phase space, or an approximate symmetry, can travel a macroscopic distance before decaying, thereby producing displaced vertices that are largely inaccessible to conventional prompt searches. Consequently, the study of searches for LLP at the LHC have attracted considerable attention. Recently, the LHC phenomenology of (pseudo)scalar LLPs has been extensively studied in various extensions of the SM, such as the axionlike particles~\cite{Rygaard:2023dlx,Wang:2024ieo,Wang:2024zky,Wang:2026qkv,Yue:2025wkn,Yue:2026dmy,Yue:2026nme,Alimena:2026flb}, the real scalar extension of SM~\cite{Liu:2022nvk,Wang:2026ifw,Wang:2026ika}, specific realizations of two-Higgs-doublet models (2HDMs)~\cite{Kling:2022uzy,Haisch:2023rqs,Liu:2024azc,Shan:2024pcc,Kim:2025tuz,Qi:2025qsj,Wang:2025zhd}, and non-minimal supersymmetric frameworks~\cite{Ellwanger:2009dp,Cao:2013gba,Adhikary:2022pni}.

However, the flavor structure of long-lived scalars remains largely unexplored. In particular, sufficient small lepton-flavor-violating (LFV) couplings or some approximate symmetry can suppress the decay width and induce macroscopic lifetimes, resulting in distinctive displaced LFV signatures. These signatures provide a complementary probe of scalar flavor violation and establish a direct connection between lepton-flavor physics and the search for LLP.



In this work, we study the LFV decay of a long-lived pseudoscalar (A) into $\mu\tau$, focusing on displaced-vertex (DV) signatures at the LHC. To date, the ATLAS and CMS collaborations have searched for LLP undergoing LFV decays into the $e\mu$ final state~\cite{CMS:2016isf,CMS:2021kdm}, whereas the $\mu\tau$ channel remains experimentally unexplored. This makes long-lived $A\to\mu\tau$ decays to be a particularly well-motivated target for phenomenological studies at colliders. To the best of our knowledge, this is the first dedicated study of LLP decays into $\mu\tau$. We take the 2HDM with a $Z_4$ symmetry as a showcase, hereafter referred to as the $Z_4$-2HDM~\cite{Abe:2019bkf}. Unlike the conventional 2HDM with a $Z_2$ symmetry, the $\mu$-$\tau$-philic LFV couplings of the additional scalars ($H$, $A$, and $H^\pm$) arise naturally from the $Z_4$ charge assignments. These couplings can also provide a viable contribution to the anomalous magnetic moment of the muon~\cite{Abe:2019bkf,Wang:2019ngf,Wang:2021fkn}. We focus on the process $pp\to A\phi$, followed by $\phi\to AV$, where $\phi=H,H^{\pm}$ and  $V=Z,W^{\pm}$. Considering the subsequent LFV decays $A\to\mu\tau$, hadronic $\tau$ decay modes, and the leptonic decays of $Z$ and $W$ bosons, we carry out analyses for these two signatures. 

The structure of the paper is organized as follows. In section~\ref{sec:model}, we give a brief review of the Z4-2HDM. Section~\ref{sec:analysis} is devoted to the simulation and analysis of the LLP signal, including $l^+l^-+$ DVs and $l^{\pm}+\missE $ +DVs channels.
Finally, our conclusions are presented in section~\ref{sec:conclu}.

\section{Model}
\label{sec:model}
\subsection{Theoretical Framework}
The 2HDM is one of the most popular and well-motivated extensions of the SM. In contrast to the SM, which contains only one scalar doublet and hence one physical Higgs boson after electroweak symmetry breaking (EWSB), the 2HDM introduces an additional scalar doublet, leading to a richer scalar sector. 

In Ref.~\cite{Abe:2019bkf}, an interesting realization of the 2HDM with a $Z_4$ symmetry was proposed.
Concretely, the charge assignment of fields under the abelian discrete $Z_4$ symmetry is shown in Table I. In the table, $Q^i_L$ denote the three generations of left-handed quark doublets and $U^i_R$, $D^i_R$ denote the up-type and down-type right-handed quark fields, respectively, with generation index $i$. For leptonic sector, $L_L$ with lepton superscript represent the three generation lepton left-handed fields. And all the right-handed lepton fields are denoted by $E^i_R$, with $E^i=e,~\mu,~\tau$.

\begin{table}[h]
\caption{The $Z_4$ charge assignment.}
\label{tab:matter}
\begin{tabular}{|c||c|c|c||c|c|c||c|c|c||c|c|}
\hline
&~~$Q_L^{i}$~~&~~$U_R^i~~$&~~$D_R^i$~~&~~$L_L^e$~~&~~$L_L^\mu$~~&~~$L_L^\tau$~~&~~$e_R$~~&~~$\mu_R$~~&~~$\tau_R$~~&~~$\Phi_1$~~&~~$\Phi_2$~~\\ \hline
    ~~Z$_4$~~& 1         & 1       & 1       & 1          & $i$             & $-i$          & 1     & $i$        & $-i$     & $1$  & -1     \\ \hline
\end{tabular}
\end{table}

The scalar potential consistent with $Z_4$ symmetry is
given by~\cite{Abe:2019bkf,Wang:2019ngf}
\begin{eqnarray} \label{V2HDM} \mathrm{V} &=& Y_1
(\Phi_1^{\dagger} \Phi_1) + Y_2 (\Phi_2^{\dagger}
\Phi_2)+ \frac{\lambda_1}{2}  (\Phi_1^{\dagger} \Phi_1)^2 +
\frac{\lambda_2}{2} (\Phi_2^{\dagger} \Phi_2)^2  \nonumber \\
&&+ \lambda_3
(\Phi_1^{\dagger} \Phi_1)(\Phi_2^{\dagger} \Phi_2) + \lambda_4
(\Phi_1^{\dagger}
\Phi_2)(\Phi_2^{\dagger} \Phi_1)\nonumber \\
&&+ \left[\frac{\lambda_5}{2} (\Phi_1^{\dagger} \Phi_2)^2 + \rm
h.c.\right].
\end{eqnarray}
We consider the CP-conserving case, and all $\lambda_i$ are taken to be real. Furthermore, the $\Phi_1$ field  develops the vacuum expectation value (VEV) $v=246$ GeV as in the SM. The additional doublet $\Phi_2$ is assumed to have a vanishing VEV. The two complex
scalar doublets can be written as
\begin{equation} \label{field}
\Phi_1=\left(\begin{array}{c} G^+ \\
\frac{1}{\sqrt{2}}\,(v+h+iG^0)
\end{array}\right)\,, \ \ \
\Phi_2=\left(\begin{array}{c} H^+ \\
\frac{1}{\sqrt{2}}\,(H+iA)
\end{array}\right). \nonumber
\end{equation}

Here, the $G^0$ and $G^+$ are the Nambu-Goldstone bosons eaten by corresponding gauge bosons. The $H^+$ and $A$ are the mass eigenstates of the charged Higgs boson and CP-odd Higgs boson. And $h$ and $H$ are mass eigenstates of the two CP-even Higgses, meanwhile there is no mixing between them. The light CP-even Higgs $h$ is identified as the observed Higgs particle with a mass of 125 GeV.
 
 The $Y_1$ is determined by requiring the scalar potential minimization condition: $Y_1=-\frac{1}{2}\lambda_1 v^2$.
After EWSB, the masses of these new physical scalar states are given as
\bea \label{masshp}
 m_{H^\pm}^2  = Y_2+\frac{\lambda_3}{2} v^2, \\ \nonumber
 m_{A}^2  = m_{H^\pm}^2+\frac{1}{2}(\lambda_4-\lambda_5) v^2,\\ \nonumber
 m_{H}^2  = m_{A}^2+\lambda_5 v^2.
 \eea

The masses of fermions are obtained from the Yukawa interactions with $\Phi_1$,
 \beq \label{yukawacoupling} - {\cal L} = y_u\overline{Q}^i_L \,
\tilde{{ \Phi}}_1 \,U^i_R + y_d\overline{Q}^i_L\,{\Phi}_1 \, D^i_R +  y_\ell\overline{L}^i_L \, {\Phi}_1
\, E^i_R + \mbox{h.c.}, \eeq
where $\widetilde\Phi_{1}=i\tau_2 \Phi_{1}^*$, $Q_L^T=(u_{Li}\,,d_{Li})$, $L_L^T=(\nu_{Li}\,,\ell_{Li})$ 
with $i$ being generation indices.

It is interesting that the $Z_4$ symmetry allows $\Phi_2$ to have $\mu$-$\tau$ interactions \cite{Abe:2019bkf},
\bea\label{lepyukawa2}
- {\cal L}_{LFV} &=&  \sqrt{2}~\rho_{\mu\tau} \,\overline{L^\mu_{L}} \, {\Phi}_2
\,\tau_R  \, + \sqrt{2}~\rho_{\tau\mu}\, \overline{L^\tau_{L}} \, {\Phi}_2
\,\mu_R \, + \, \mbox{h.c.}\,. \eea
From this Largrangian, we can obtain $\mu$-$\tau$ LFV couplings of extra Higgses ($H$, $A$, and $H^\pm$). For simplicity, we assume the Yukawa matrix of $\Phi_2$ is CP-conserving, i.e., $\rho_{\mu\tau}$ and $\rho_{\tau\mu}$ are real and $\rho_{\mu\tau} =\rho_{\tau\mu}\equiv\rho$.

\subsection{Relevant constraints}
The relevant theoretical and experimental constraints must be imposed to restrict the viable parameter space. In particular, the conditions for the scalar potential to be bounded from below, thereby ensuring vacuum stability at tree level, are given by \cite{Deshpande:1977rw}
\beq
\lambda_1 > 0,~~\lambda_2 > 0,~~\lambda_3 + \sqrt{\lambda_1\lambda_2} > 0,~~\lambda_3 + \lambda_4 - \mid\lambda_5\mid +\sqrt{\lambda_1\lambda_2} > 0.
\eeq

We further require perturbative unitarity of the scalar sector. At tree level, this amounts to demanding that the eigenvalues of the coupled-channel $2\to2$ scalar scattering matrix remain below $8\pi$ in magnitude. The resulting conditions on the quartic couplings are \cite{Kanemura:1993hm,Akeroyd:2000wc},
\begin{eqnarray} \label{unitarity}
|a_{\pm}|, |b_\pm|, |c_\pm|, |{ e}_\pm|, |{ f}_\pm|, |{ g}_\pm|
\,\le\, 8\pi \,
\end{eqnarray}
with 
\begin{eqnarray}
a_\pm^{} &=& \tfrac{3}{2}(\lambda_1+\lambda_2) \pm \sqrt{\tfrac{9}{4}(\lambda_1-\lambda_2)\raisebox{0.3pt}{$^2$}+(2\lambda_3+\lambda_4)^2} \,, \nonumber\\
b_\pm^{} &=& \tfrac{1}{2}(\lambda_1+\lambda_2) \pm
\sqrt{\tfrac{1}{4}(\lambda_1-\lambda_2)\raisebox{0.3pt}{$^2$}+\lambda_4^2} \,,\nonumber \\
c_\pm^{} \,&=&\, \tfrac{1}{2}(\lambda_1+\lambda_2) \pm
\sqrt{\tfrac{1}{4}(\lambda_1-\lambda_2)\raisebox{0.3pt}{$^2$}+\lambda_5^2} \,, \nonumber\\
{ e}_\pm^{} &=& \lambda_3^{} + 2 \lambda_4^{} \pm 3 \lambda_5^{} \,, \nonumber\\
{ f}_\pm^{} \,&=&\, \lambda_3^{} \pm \lambda_4^{} \,,\nonumber\\
{ g}_\pm \,&=&\, \lambda_3^{} \pm \lambda_5^{} \,.
\end{eqnarray}

The additional scalar states contribute to the oblique parameters via their loop corrections to the gauge-boson two-point functions. The constraints from the oblique parameters strongly prefer a mass spectrum with either $m_H\simeq m_{H^\pm}$ or $m_A\simeq m_{H^\pm}$ \cite{Wang:2022yhm} . In our analysis, we adopt the former choice, namely $m_H=m_{H^\pm}$.


To further ensure the validity of the perturbative expansion, we additionally impose a naive perturbativity bound on the quartic couplings, \(|\lambda_i| < 4\pi\). At tree level, the couplings of the 125 GeV Higgs boson are identical to their SM values. The charged scalar can nevertheless modify the $h \to \gamma\gamma$ decay rate through  one-loop contribution. We require the Higgs diphoton signal strength to satisfy $0.98 \leq \mu_{\gamma\gamma} \leq 1.22$~ \cite{ParticleDataGroup:2024cfk}.
In addition, the SM-like Higgs boson can decay into two long-lived $A$ bosons if $m_A < 62.5~\mathrm{GeV}$. To our knowledge, neither ATLAS nor CMS has reported a dedicated search for displaced $A \to \mu\tau$ decays in events from $h \to AA$. However, the searches for a pair of displaced vertices from LLPs decaying into hadronic jets have been extensively investigated. Taking the strongest limit from those searches, we adopt $\mathrm{Br}(h \to AA) < 0.1\%$ ~\cite{ATLAS:2022gbw,ATLAS:2025pak}.

\begin{figure}[h]
    \centering
    \begin{subfigure}[b]{0.45\textwidth}
        \centering
        \includegraphics[width=\textwidth]{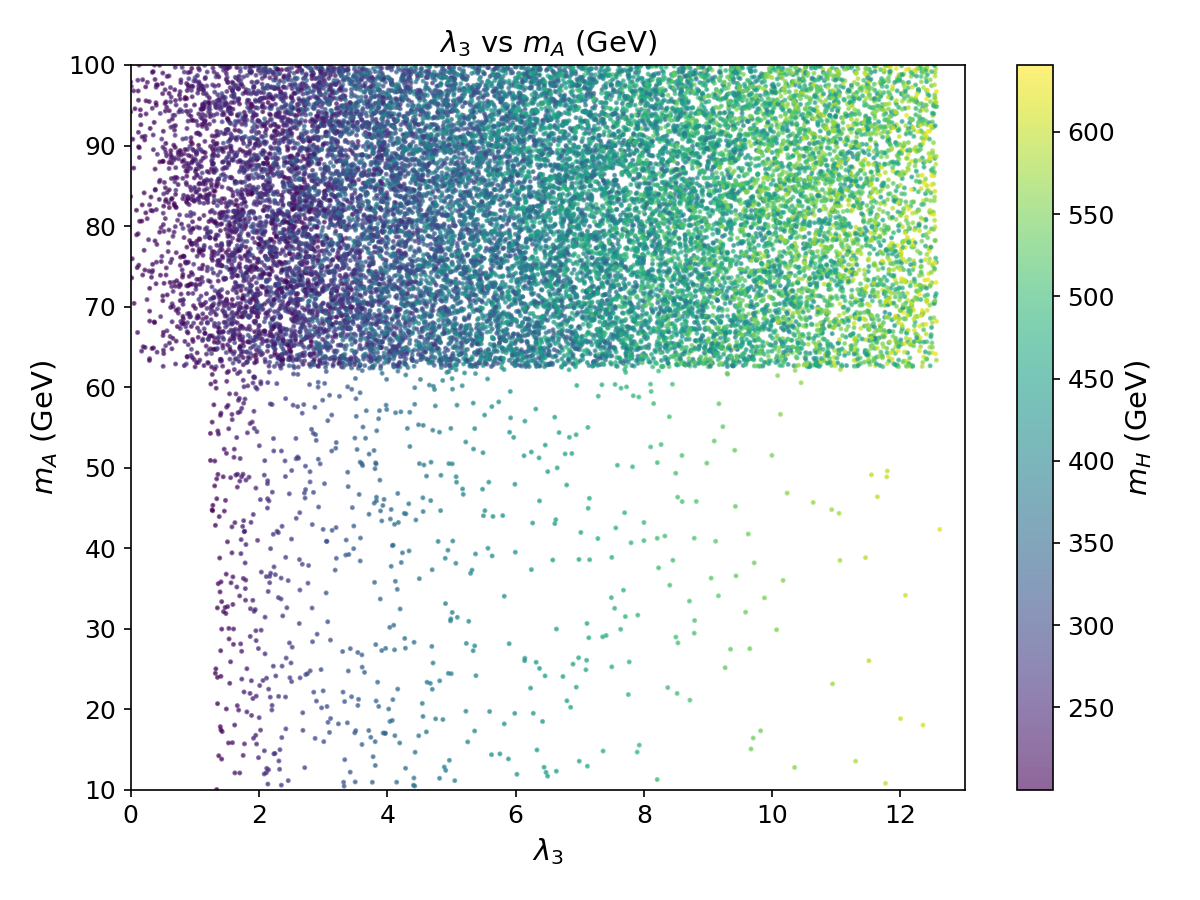}
    \end{subfigure}
    \begin{subfigure}[b]{0.45\textwidth}
        \centering
        \includegraphics[width=\textwidth]{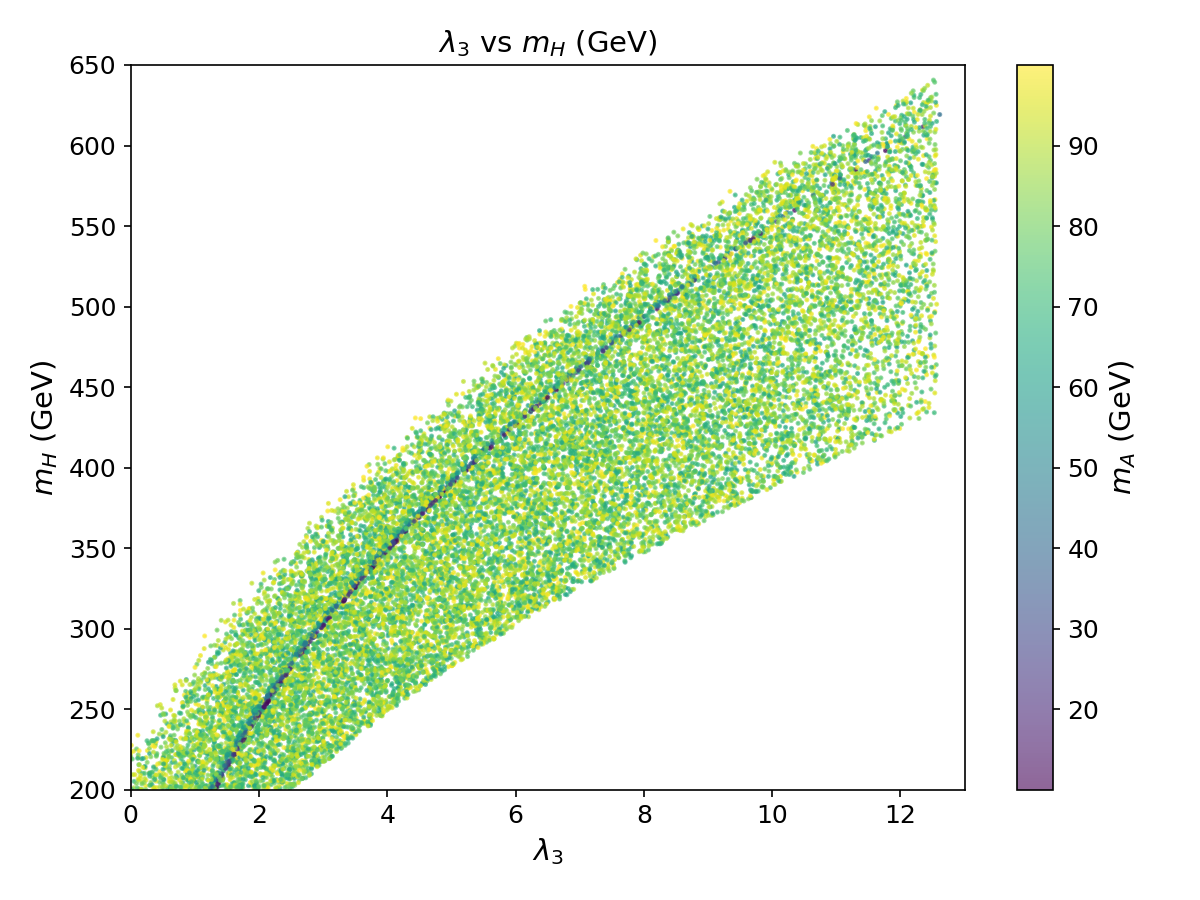}
     \end{subfigure}
    
    \caption{Parameter points surviving all relevant theoretical and experimental constraints, projected onto the $\lambda_3$-$m_A$ (left) and $\lambda_3$-$m_H$ (right) planes.}
    \label{fig:param_space}
\end{figure}

After imposing all the theoretical and experimental constraints discussed above, we perform a random scan over the model parameter space. The surviving parameter points are presented in Fig.~\ref{fig:param_space}, which displays the correlations among the quartic coupling \(\lambda_3\), the heavy CP-even Higgs mass \(m_H\), and the CP-odd Higgs mass \(m_A\). 

The left panel of Fig.~\ref{fig:param_space} displays the \(\lambda_3\)-\(m_A\) plane, where the color gradient represents \(m_H\). 
For \(m_A > 62.5\)~GeV, the decay channel \(h \to AA\) is kinematically forbidden. Although the decay $h\to A A^{*}$, with one \(A\) off shell, may still occur, its branching ratio is strongly suppressed by the feeble couplings of the long-lived pseudoscalar. As a result, a dense population of points across the parameter space is allowed for  \(m_A > 62.5\)~GeV. Conversely, for \(m_A < 62.5\)~GeV, the stringent constraint from \(\text{BR}(h \to AA) < 0.1\%\) requires the \(hAA\) coupling to be highly suppressed, which significantly reduces the allowed parameter space.


The right panel displays the viable parameter space in the \(\lambda_3\)-\(m_H\) plane, with the color gradient encoding the mass \(m_A\). A positive correlation between $\lambda_3$ and $m_H$ is evident, and the allowed points form a distinct band shape by the theoretical  and experimental bounds. Specifically, the dark purple points represent the region with \(m_A < 62.5~\mathrm{GeV}\), while the light green to yellow points correspond to \(m_A > 62.5~\mathrm{GeV}\). This separation further reflects the threshold behavior observed in the left panel.

\section{Collider Analysis}
\label{sec:analysis}
 
\begin{figure}[h]
\centering
\includegraphics[width=0.8\textwidth]{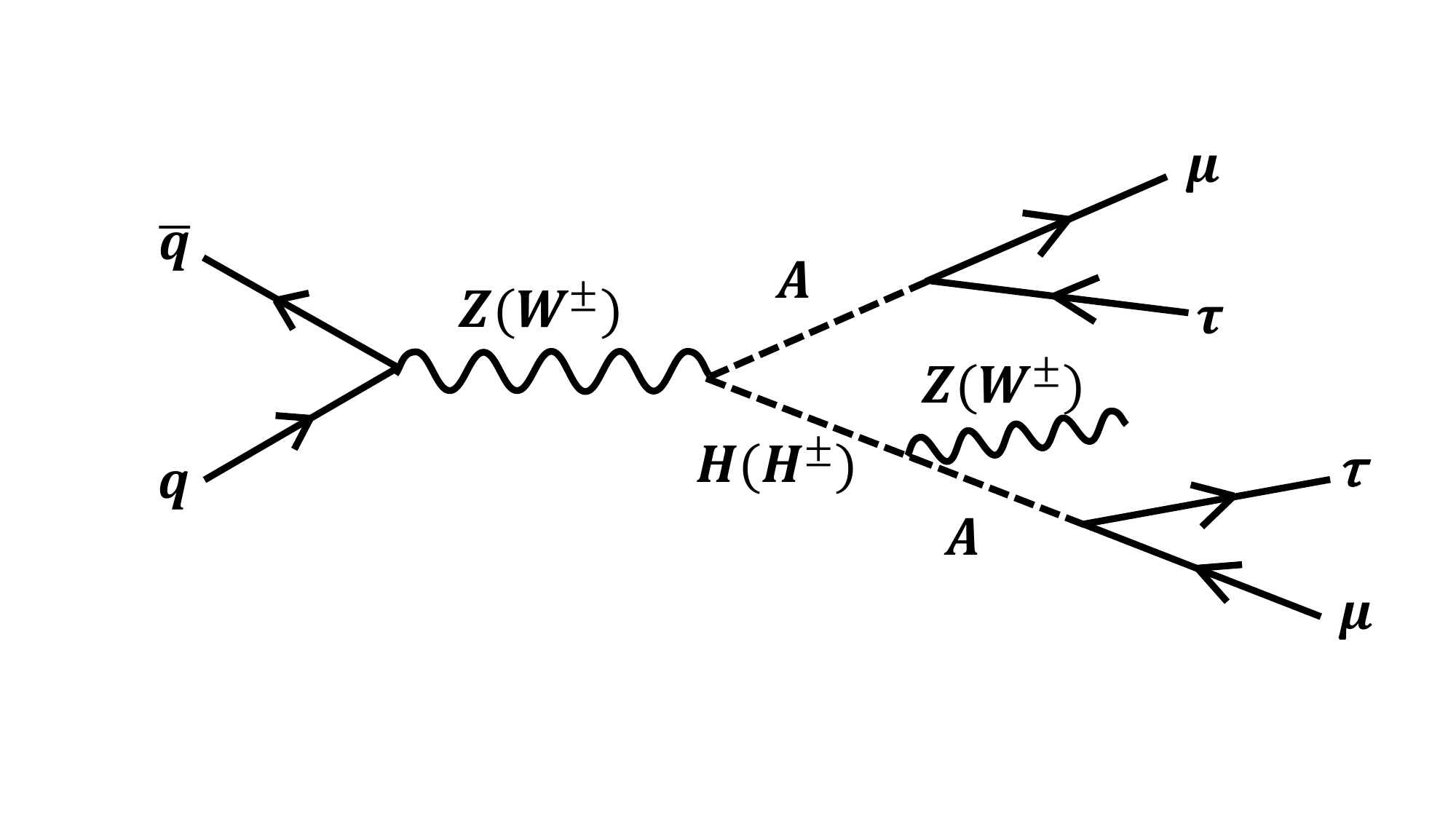}
\caption{The typical feynman diagram for the process $pp \to ZAA$ and $pp \to W^{\pm}AA$ followed by the decay $A\to \tau \mu$. 
}
\label{fig:my_label}
\end{figure}

As discussed in the above section, within the $Z_4$-2HDM framework, the Yukawa couplings of $H$, $A$, and $H^\pm$ are $\mu$-$\tau$-philic, with no other Yukawa couplings. This distinctive Yukawa structure leads to characteristic collider phenomenology. Given its exclusive decay into the $\mu \tau$ final state, the pseudoscalar $A$ can acquire a macroscopic lifetime if the Yukawa coupling $\rho$ is sufficiently small or its mass is sufficiently low.

Since the additional scalars do not couple to quarks, direct production of $A$ at the LHC proceeds predominantly through electroweak interactions, as shown in~Fig.\ref{fig:my_label},
\begin{align}
pp\to & Z^* \to HA \to ZAA, \\ 
pp\to & W^* \to H^\pm A \to W^\pm AA. 
\label{process1}
\end{align}
In the regime $m_H= m_{H^\pm}\gg m_A$, the heavier states $H$ and $H^\pm$ predominantly undergo the cascade decays
$H\to AZ$ and $H^\pm\to AW^\pm$, respectively.



\begin{figure}[h]
\centering
\includegraphics[width=0.7\textwidth]{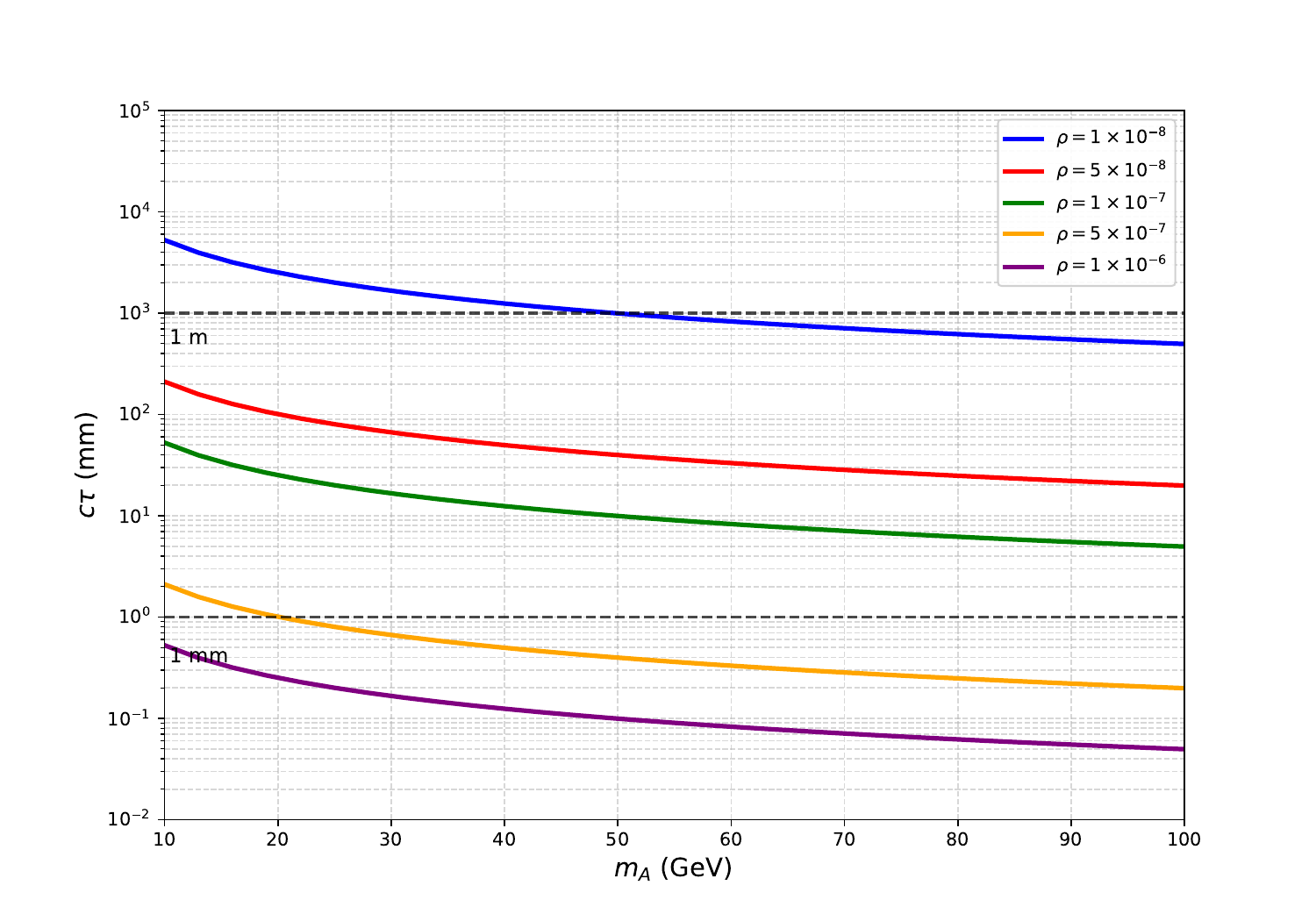}
\caption{The proper decay length $c\tau_A$ as a function of $m_A$ for several representative values of the $\mu$-$\tau$ Yukawa coupling $\rho$. The horizontal dashed lines indicate the reference lengths of 1~m and 1~mm, respectively.}
\label{fig:ctau}
\end{figure}

\begin{figure}[h]
\centering
\includegraphics[width=0.6\textwidth]{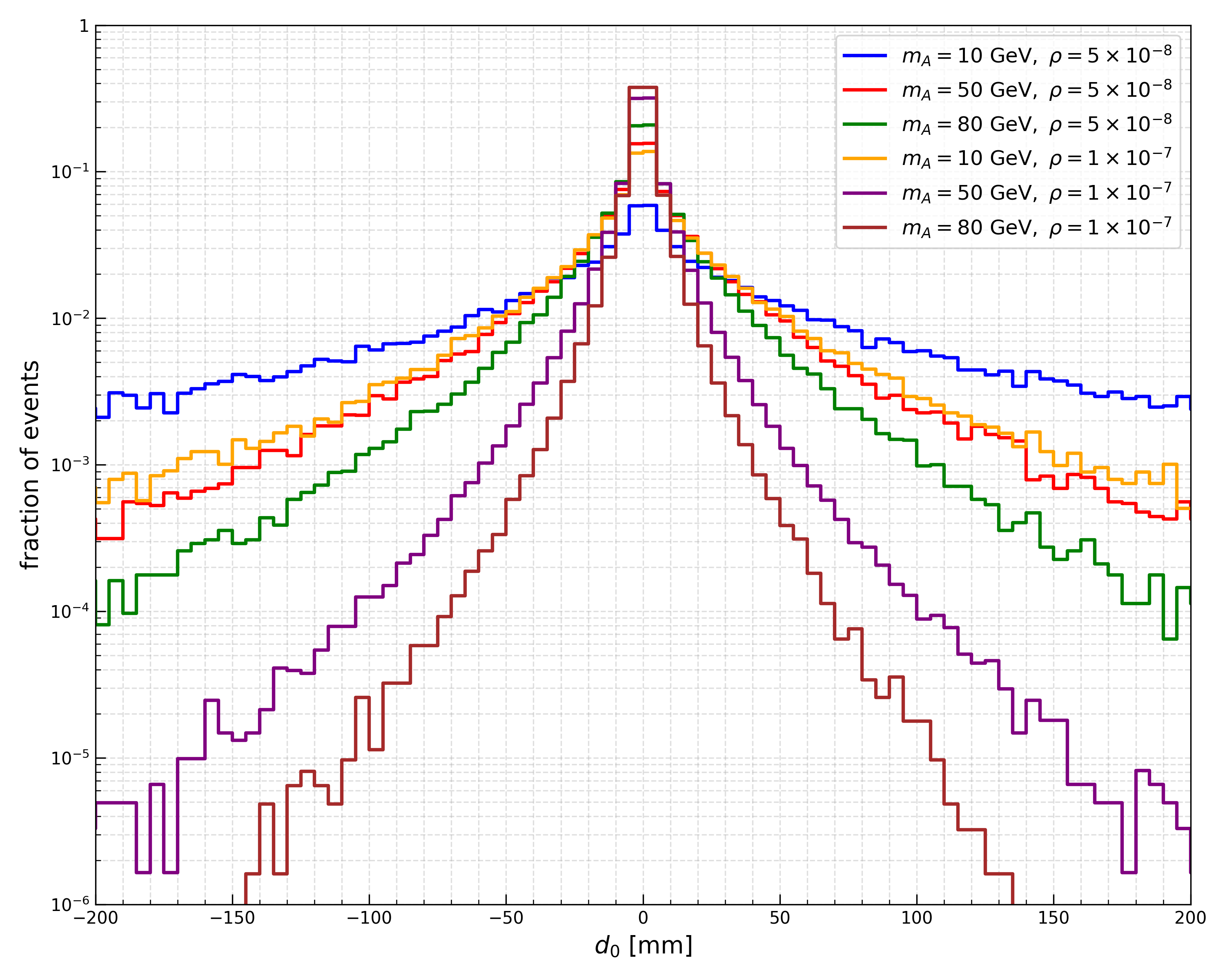}
\caption{The normalized distribution for impact factor $d_0$ of $\tau$ lepton in the case of $m_H=500~\mathrm{GeV}$.}
\label{fig:d0}
\end{figure}

In the simulation, we firstly generate the parton-level events by \texttt{MadGraph5\_aMC@NLO}~\cite{Alwall:2014hca,Frederix:2018nkq}.
And then the generated LHE format events are fed to \texttt{Pythia8}~\cite{Sjostrand:2014zea,Bierlich:2022pfr} for simulating radiation effects and hadronization. The detector effects are further simulated by Simplified Fast Detector Simulation tool built in Madanalysis5~\cite{Araz:2020lnp}. 
For the signal and background reconstruction, we employ the Madanalysis5~\cite{Conte:2012fm,Araz:2021akd}.


Before carrying out a detailed analysis of the signal signatures, we first examine the characteristic features of the long lived $A$. At colliders, long-lived $A$ particles do not decay immediately at the primary collision point. Instead, they travel a macroscopic distance before decaying, producing a distinct displaced vertex signature. The coupling of $A$ to the $\mu$ and $\tau$ is given by \(g = \rho/\sqrt{2}\). In the limit where the final-state lepton masses are neglected ($m_\mu,m_\tau\ll m_A$), the tree-level total decay width, including both charge-conjugate channels ($A\to\tau^-\mu^+$ and $A\to\tau^+\mu^-$), is proportional to the square of the LFV coupling $\rho$ and the mass of the pseudoscalar \(m_A\). Consequently, the proper decay length \(c\tau_A\) of the pseudoscalar is inversely proportional to these parameters, and can be expressed as:
\begin{equation}
c\tau_A = \frac{\hbar c}{\Gamma(A \to \tau\mu)} \simeq \frac{8\pi \hbar c}{m_A |\rho|^2} \, .
\label{eq:ctau}
\end{equation}
In Fig.~\ref{fig:ctau}, we show \(c\tau_A\) as a function of the mass parameter \(m_A\) for several representative values of the \(\mu\)-\(\tau\) Yukawa coupling \(\rho\). The horizontal dashed lines indicate the reference lengths of 1 m and 1 mm, respectively. As shown, \(c\tau_A\) decreases with increasing \(m_A\) and is highly sensitive to the coupling \(\rho\).


We also present the normalized distribution of impact parameter $d_0$ of tracks in $\tau$ lepton in Fig.~\ref{fig:d0}. Although $d_0$ is widely distributed, it is mainly populated in the small $|d_0|$ region. Generally, a lighter $A$ tends to be more boosted and to have a longer laboratory decay length, which allows it to populate a broader $|d_0|$ region. For the same $m_A$, a smaller coupling $\rho$ leads to a longer proper decay length and hence broader $d_0$ distribution.  

In the processes considered here, the associated $Z$ or $W$ boson decays into a pair of isolated charged leptons or a charged lepton accompanied by missing transverse energy, respectively. The leptons in the final state provide effective trigger. In the following analysis, we will examine these two signatures.

\subsection{The signature of $l^+l^-+$ DVs}

We firstly consider that the accompanying $Z$ boson in the process decays into two isolated charged leptons ($l=e,\mu$) and analyze the signature of $l^+l^-+$DVs. In the following analysis, the muon emerging from the decay products of an LLP, referred to as displaced muon, exhibits a distinct macroscopic displacement compared to prompt leptons that originate from $Z$ decay. All the leptons are required to have $p_T^l > 10 \text{GeV}$ and the highest $p_T$ lepton is required to have $p_T^l > 20$ GeV. The invariant mass of the pair of prompt leptons is required to fall between 70 and 110 GeV. For displaced muons, the trajectories can be reconstructed by combining the information from the tracker and the muon system, or by using only the muon system. Given the complexity of DV reconstruction for a $\mu-\tau$ pair, we focus only on the case in which muons are reconstructed using both the tracker and the muon system. 
 
In this work, we consider the hadronic $\tau$ decays ($\tau_h$). In this case, a $\tau_h$ typically yields either one or three tracks of charged particles ($\pi^{\pm}$ or $K^{\pm}$), along with a neutrino and, in some cases, up to two neutral pions. Consequently, a $\tau_h$ is characterized as a jet by a narrow, collimated energy deposition profile in the calorimeter system and by only a few closely spaced charged-particle tracks. 

Although quark and gluon jets could fake $\tau$-jets due to their substantial production rates, they generally have a higher mass than $\tau_h$, with the higher particle multiplicity and wider angular separation. In our simulation, an identification efficiency for $\tau$-jet of 70\% is taken.  

In order to filter signal events, the tracks of displaced muons and each track in $\tau$-jets are required to satisfy $|d_0|>2\text{mm}$, where $d_0$ is transverse impact parameter. 
We further proceed to vertex-level selections with the conditions listed below:

\begin{itemize}
\item There exist two DVs, i.e., $n_{DV}=2$. Each DV is relevant to one $\mu$ and one $\tau$.  
\item $2\text{mm}< L_{xy}$, $|z| < 300\text{mm}$ for DVs are required, where $L_{xy}$ and $|z| $ are distance of the vertex to the interaction point(IP) in the transverse and longitudinal directions, respectively. 
\item The four-momentum of displaced $\mu$ and $\tau$ relevant to the same DV are summed together to yield the DV’s four-momentum. And the masses of DVs are required be larger than 8 GeV.
\end{itemize}

\begin{figure}[h]
\centering
\includegraphics[width=0.7\textwidth]{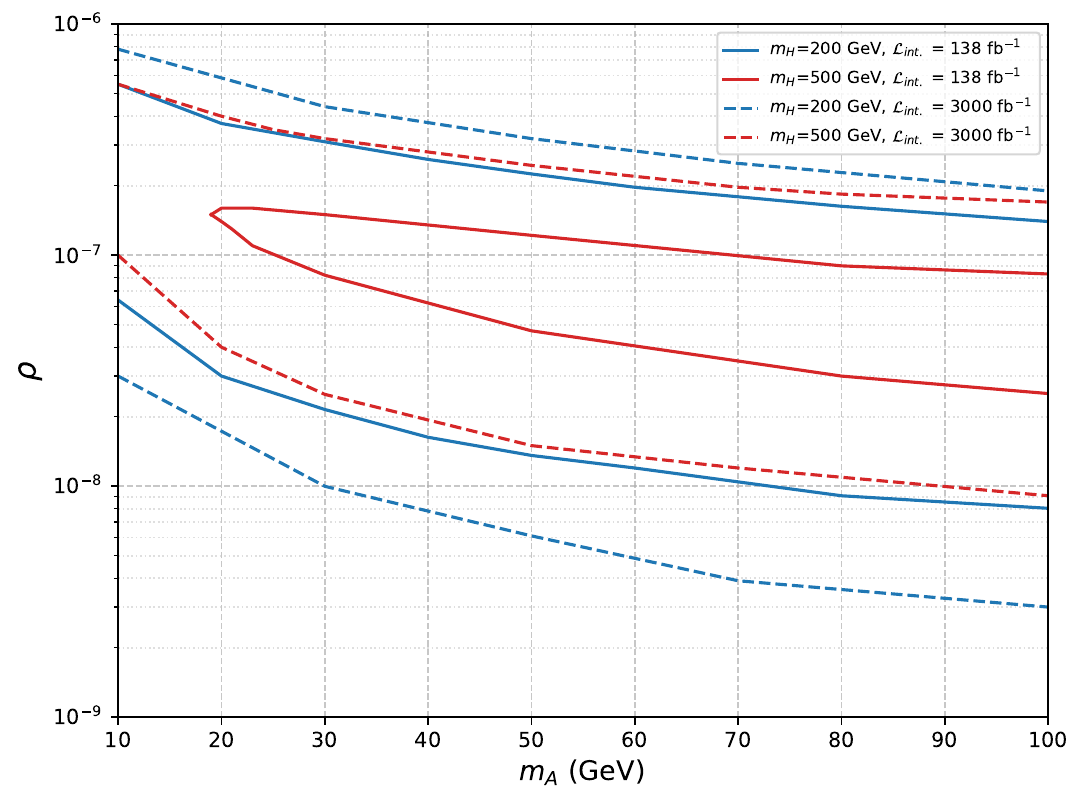}
\caption{For the signature of $l^+l^-+$ DVs, sensitivity to \(\rho\) as a function of \(m_A\) at the 95\% confidence level.}
\label{fig:sensiZZA}
\end{figure}

The events from decays of heavy flavor hadrons, comic rays, and random track crossings can induce DVs. However, the background is generally reduced to a negligible level by our DV reconstruction requirements. Considering the vanishing expected background, a signal-event number of 3 is taken to set the 95\% CL exclusion limit.

In Fig.~\ref{fig:sensiZZA}, we present the expected 95\% C.L. exclusion limits in the $m_A$-$\rho$ plane for two representative values of the heavy Higgs mass, $m_H=200$ and 500 GeV, with integrated luminosities of 138 fb$^{-1}$ and 3000 fb$^{-1}$. These two integrated luminosities we took correspond to the CMS Run 2 integrated luminosity and the total luminosity of the HL-LHC, respectively. For a given $m_A$, the sensitivity is restricted to a finite range of the Yukawa coupling $\rho$. For relatively large values of $\rho$, the pseudoscalar $A$ tends to decay close to the primary interaction point, making it difficult for the decay products to satisfy the impact parameter requirements. Conversely, for sufficiently small values of $\rho$, the pseudoscalar becomes too long-lived to decay within the fiducial volume of the inner detector. These two effects determine the upper and lower boundaries of the exclusion regions, respectively.

As shown in Fig.~\ref{fig:sensiZZA}, the sensitivity generally extends to smaller values of $\rho$ as $m_A$ increases. This behavior can be partly understood from the dependence of the proper decay length on $m_A$ and $\rho$, as given in Eq.~\eqref{eq:ctau}. Moreover, the larger invariant mass of the decay products of a heavier $A$ facilitates the reconstruction of DVs satisfying the invariant mass requirement. In addition, for a heavier $A$, the smaller boost factor makes the decay products difficult to escape the detector.

The sensitivity also exhibits a strong dependence on the heavy Higgs mass $m_H$. Compared with the case of $m_H=500$ GeV, the $m_H=200$ GeV scenario provides a substantially wider exclusion region, mainly owing to the larger production cross section of the $pp\to HA$ process. For $m_H=500$ GeV, the sensitivity at an integrated luminosity of 138 fb$^{-1}$ is rather limited, particularly in the low-$m_A$ region.

With an integrated luminosity of 3000 fb$^{-1}$ at the HL-LHC, the sensitivity is significantly improved for both heavy Higgs mass benchmarks. In particular, for $m_H=200$ GeV and $m_A\simeq 30-100$ GeV, the HL-LHC can probe $\rho$ down to a lower bound in the range approximately $10^{-9}-10^{-8}$, demonstrating the potential of this channel to explore extremely small LFV Yukawa couplings.


\subsection{The signature of $l^{\pm}+\missE $ +DVs}

In the above subsection, we consider the process $pp\to Z^* \to HA \to ZAA$ and examine the possibility of detecting the signal of two LFV DVs with a pair of opposite-sign leptons. Here, we consider the signature of $l^{\pm}+\missE$ +DVs derived from the process $pp\to W^{\pm*} \to H^{\pm}A \to W^{\pm}AA$, followed by $W^{\pm*} \to l^{\pm} \nu$. 
We require $p_T$ of the prompt lepton to satisfy $p_T^l > 25 \text{GeV}$ and the missing energy satisfy $\missE > 25 \text{GeV}$. We also require the transverse mass of the lepton–neutrino system to satisfy $m_T > 50 \text{GeV}$, where $m_T=\sqrt{ 2p_T^l \missE (1-cos\Delta \phi) }$. For displaced muon, $\tau$-jets as well as DVs reconstruction, we apply same selections criteria as those in above subsection.

\begin{figure}[h]
\centering
\includegraphics[width=0.7\textwidth]{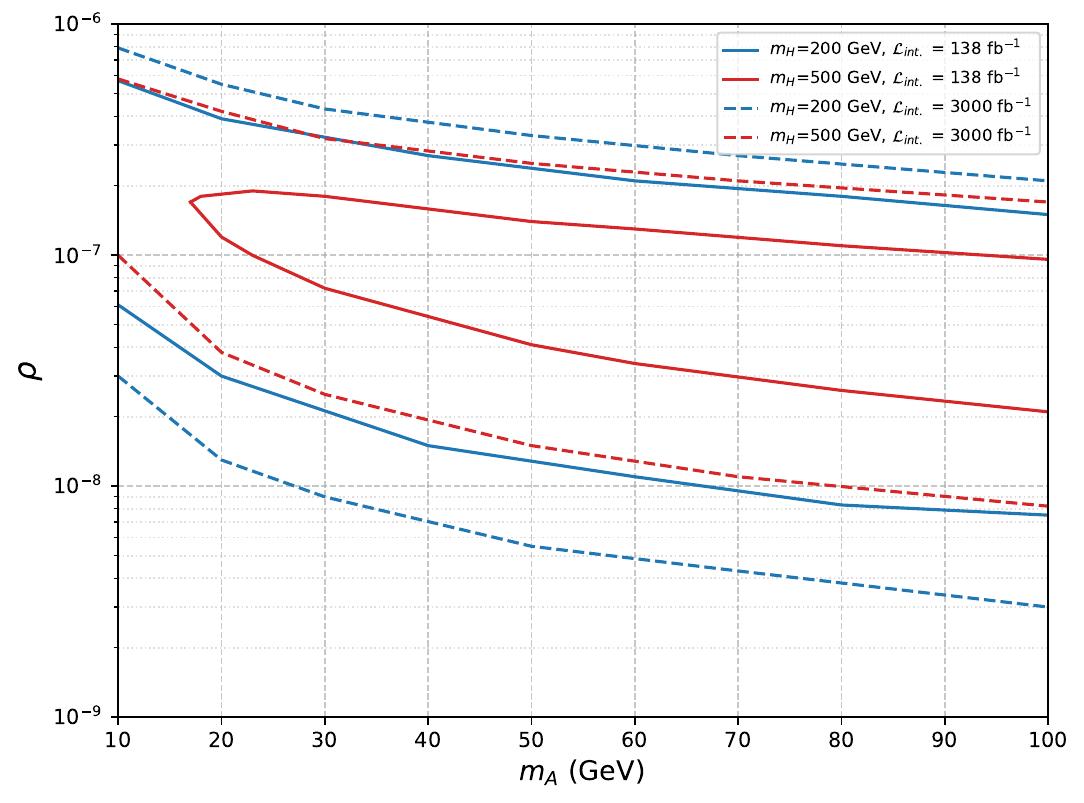}
\caption{For the signature of $l^{\pm}+\missE $ +DVs, sensitivity to \(\rho\) as a function of \(m_A\) at the 95\% confidence level.}
\label{fig:sensiWAA}
\end{figure}

The expected 95\% C.L. exclusion limits for the $\ell^\pm+E_T^{\rm miss}+\mathrm{DVs}$ channel are presented in Fig.~\ref{fig:sensiWAA} in the $m_A$-$\rho$ plane for $m_{H^\pm}=200$ and 500 GeV. Similar to the $\ell^+\ell^-+\mathrm{DVs}$ channel discussed above, the sensitivity is restricted to an intermediate range of $\rho$, reflecting the interplay between the proper decay length of $A$ and the DV reconstruction requirements.

Compared with the $\ell^+\ell^-+\mathrm{DVs}$ channel, the $\ell^\pm+E_T^{\rm miss}+\mathrm{DVs}$ channel generally provides a slightly wider exclusion region. This improvement can be attributed to the larger production rate of the charged-current process $pp\to H^\pm A$, together with the larger leptonic branching fraction of the $W$ boson compared with that of the $Z$ boson. Although the two channels employ different selections for the prompt objects, they exhibit similar sensitivity to the coupling $\rho$ owing to the same topological structure and DV selection criteria.

For $m_{H^\pm}=200$ GeV, HL-LHC sensitivity to $\rho$ can reach down to a few $\times 10^{-9}$ when $m_A>27$ GeV with an integrated luminosity of 3000 fb$^{-1}$. Even for the heavier charged Higgs, $m_{H^\pm}=500$ GeV, a substantial region of the parameter space can be probed at HL-LHC. These results demonstrate that the $\ell^\pm+E_T^{\rm miss}+\mathrm{DVs}$ channel provides a complementary and competitive probe of long-lived pseudoscalars with LFV decays into $\mu\tau$.

\section{Conclusion}
\label{sec:conclu}
Both the ATLAS and CMS collaborations have searched for a pair of leptons originating from a displaced vertex (DV)~\cite{ATLAS:2015oan,CMS:2014hka,CMS:2015pca,CMS:2016isf}, including same-flavor leptons and the $e$-$\mu$ case~\cite{CMS:2016isf}. However, the LLP signal with LFV decay into a $\mu-\tau$ pair has not been studied experimentally. In this work, we analyze the long-lived pseudoscalar $A$ with exclusive decay to a $\mu$-$\tau$ pair in the framework of the $Z_4$-2HDM. This is, to the best of our knowledge, the first dedicated study of long-lived LFV signals in the $\mu \tau$ channel at the LHC, thereby extending the existing DV searches beyond the same-flavor and $e-\mu$ final states.

We have analyzed two signal channels, $l^+l^-+~\mathrm{DVs}$ and $l^\pm+\missE+~\mathrm{DVs}$.
The expected 95\% C.L. exclusion limits in the ($m_A$, $\rho$) plane have been presented for $m_H=200~\mathrm{GeV}$ and $500~\mathrm{GeV}$, with integrated luminosities of 138 fb$^{-1}$ and 3000 fb$^{-1}$. For a given $m_A$, the sensitivity is restricted to a finite range of the Yukawa coupling $\rho$. The loss of sensitivity at too long and too short lifetimes sets the lower and upper boundaries of the exclusion regions in $\rho$, respectively. For $m_H(m_H^{\pm})=200~\mathrm{GeV}$, both channels can probe $\rho$ down to approximately $10^{-9}$ over a wide range of $m_A$ with an integrated luminosity of 3000 fb$^{-1}$.

In addition, there exit another signal channel for the process we considered, the jets + DVs channel, which presents a significant challenge. Our preliminary estimates indicate that only a very small fraction of signal events survive the stringent high-$p_T$ jet trigger requirements imposed to suppress the large QCD background. Future developments in dedicated displaced-vertex triggers at the main LHC detectors could enhance the prospects for exploring this channel.

In the above analysis, we adopt the $Z_4$-symmetric 2HDM as a benchmark model, with the pseudoscalar $A$ serving as the LLP candidate. However, the proposed search strategy is not restricted to this specific model and can be extended to other scenarios featuring LLPs with muon–tau flavor-violating couplings.

\section*{Acknowledgements}
We would like to thank  Zeren Simon Wang for helpful discussions. This work was supported in part by the National Natural Science Foundation of China under Grants No. 12575106. S.Y. was supported in part by the Basic Scientific Research Project of the Education Department of Liaoning Province under Grant No.LJ212610165009. L.W. was supported by the Projects No. ZR2024MA001 and
No. ZR2023MA038 supported by Shandong Provincial Natural
Science Foundation and by the National Natural Science Foundation
of China under grants No.11975013.

\bibliographystyle{unsrt}
\bibliography{refs}

\end{document}